\documentclass[pdflatex,sn-nature, iicol]{sn-jnl}  %

\usepackage{graphicx}%
\usepackage{multirow}%
\usepackage{amsmath,amssymb,amsfonts}%
\usepackage{amsthm}%
\usepackage{mathrsfs}%
\usepackage[title]{appendix}%
\usepackage{xcolor}%
\usepackage{textcomp}%
\usepackage{manyfoot}%
\usepackage{booktabs}%
\usepackage{listings}%

\theoremstyle{thmstyleone}%

\theoremstyle{thmstyletwo}%

\theoremstyle{thmstylethree}%

\begin{document}

\title[Article Title]{Confinement reverses chirality-induced edge transport in swimming \textit{Escherichia coli} bacteria}

\author[1]{\fnm{Peixin} \sur{Zhang}}%
\author[2]{\fnm{Selma Maria} \sur{Köhler}}%
\author[1]{\fnm{Francisco Goio} \sur{Castro}}%
\author*[1,3]{\fnm{Eric} \sur{Clément}}%
\author*[1,3]{\fnm{Anke} \sur{Lindner}}\email{anke.lindner@espci.psl.eu}
\author*[2]{\fnm{Andreas} \sur{Zöttl}}\email{andreas.zoettl@univie.ac.at}

\affil[1]{\orgdiv{Physique et Mécanique des Milieux Hétérogènes}, \orgname{École supérieure de physique et de chimie industrielles Paris, Université Paris Sciences et Lettres, Université Paris Cité, Sorbonne Université, CNRS}, \orgaddress{\city{Paris}, \postcode{75005}, \country{France}}}

\affil[2]{\orgdiv{Faculty of Physics}, \orgname{University of Vienna}, \orgaddress{\street{Boltzmanngasse 5}, \city{Vienna}, \postcode{1090}, \state{Vienna}, \country{Austria}}}

\affil[3]{\orgdiv{Institut Universitaire de France}, \orgaddress{\city{Paris}, \postcode{75005}, \country{France}}}

\abstract{Near flat surfaces, non-tumbling swimming bacteria typically follow clockwise circular trajectories, limiting their spreading. In the presence of lateral confining walls, bacteria transition from circular swimming to straight motion along the edges, enhancing long-range transport. We show that the clockwise handedness of the surface trajectories biases the orientation with which bacteria reach the edges, resulting in a preferred swimming direction and asymmetric edge transport. Remarkably, channel confinement tunes this chirality-induced orientation bias, allowing the preferred transport direction along the edge to be reversed. Combining two-dimensional experiments, theoretical analysis, and numerical simulations, we show that the reversal originates from a geometric filtering of bacterial trajectories reaching the edges.
In the experiments, geometric filtering acts on a more complex distribution of bacterial trajectories than the uniform initial distributions considered in the theory and simulations, influenced by the prolonged residence of bacteria near the edges.
Additional three-dimensional Lagrangian tracking experiments reveal the interplay between the two intersecting surfaces at the edge, suggesting a route to enhance transport anisotropy in experiments. Our findings establish geometric confinement as a simple strategy for controlling bacterial transport in confined microfluidic environments, with potential applications in lab-on-a-chip technologies and biomedicine. %
}


\maketitle

\section*{Introduction}\label{sec1}   

Motile bacteria such as \textit{Escherichia coli} (\textit{E.~coli}) explore their environment through run-and-tumble motion when swimming in liquid environments \cite{Lauga2016a,Wadhwa2022}. During a run, propulsion is generated by the rotation of a bundle of helical flagella attached to the cell body, resulting in nearly straight swimming, while intermittent tumbling events reorient the bacterium \cite{Berg1972,figueroa20203d}. By modulating their tumbling rate, bacteria can explore space or follow environmental gradients over significant distances even in quiescent fluids \cite{Berg1972}.

Upon reaching a wall, bacteria reorient due to steric \cite{Li2009} and hydrodynamic \cite{Berke2008} interactions. The latter can trap bacteria through the interaction of their self-generated force-dipole flow with the surface \cite{Spagnolie2012}, with stochastic effects further influencing surface retention \cite{Schaar2015,Spagnolie2015, Ezhilan2015}. As a result, bacteria accumulate near surfaces \cite{Berke2008,Li2009,figueroa2015living} and swim along them with a nearly parallel orientation \cite{Li2008,Bianchi2017}. Surface interactions can therefore profoundly alter bacterial transport and spreading compared with their bulk behavior.

  Because of the counter-rotation of the cell body and flagellar bundle, bacteria such as  \textit{E.~coli} swim in clockwise circles with radii of $\sim 5-50\mu m$ above solid surfaces \cite{Lauga2006}. This circular motion strongly limits their spreading along the surface, which occurs primarily through rotational noise causing a slow random drift \citep{10.1098/rsif.2025.0857, baillou:tel-04470609}. Eventually, bacteria escape from the surface due to fluctuations and return to the bulk \cite{Drescher2011,Schaar2015,Spagnolie2015}. For run-and-tumble bacteria, this escape is primarily governed by tumbling events \cite{Junot2022}, although  surface residence times can be very long.

In addition, the circular motion near surfaces  induces chirality in bacterial transport by causing bacteria to swim  with a well-defined direction of rotation (handedness), i.e.\ clockwise or anti-clockwise, which
is characteristic of a given bacterial species. \textit{E.~coli}, for example, swims clockwise near a solid no-slip surface, as does \textit{Bacillus subtilis}. This handedness ultimately stems from 
the chiral nature of the flagella and their direction of rotation in the presence of hydrodynamic interactions with the surface. It can nevertheless be modified by the surface boundary condition, with partial slip altering the rotation rate and even allowing a reversal from clockwise to counter-clockwise motion \cite{DiLeonardo2011,Hu2015}.

Circular surface trajectories can, however, be straightened when bacteria encounter the intersection between two surfaces. Bacteria preferentially accumulate and become hydrodynamically trapped at such intersections \cite{Shum2015}, as observed at the edges of microfluidic channels \cite{DiLuzio2005,Figueroa-Morales2015,Tokarova2021}. The direction of this edge transport may then depend on how bacteria approach the edge and possibly on the chirality of their surface trajectories. 
   
For example, \textit{E.~coli} has been reported to preferentially swim on the right-hand side of confined microfluidic channels when viewed from above \cite{DiLuzio2005}. This symmetry breaking has been associated with the chiral circular motion of bacteria near surfaces, but was also found to depend on surface properties in shallow channels, leaving its underlying mechanism not fully understood \cite{DiLuzio2005}. Moreover, a simple 2D model of a circle swimmer \cite{VanTeeffelen2008}, in the absence of surface-aligning torques, predicts edge fluxes in the opposite direction: swimmers confined between straight lateral boundaries preferentially move along the left-hand side when viewed from above \cite{Caprini2019}.

Bacteria are also known to follow or escape from surfaces as a function of surface curvature \cite{Sipos2015,Brown2015,Perez-Estay2024},
again mediated by hydrodynamic trapping and noise \cite{Spagnolie2015}. In the presence of obstacles with
sufficiently large curvature, swimming bacteria are consequently scattered off \cite{Spagnolie2015,Sipos2015,Brown2015}, while for small
curvature they can follow obstacle boundaries and get trapped for long times \cite{Spagnolie2015,Sipos2015}.
Bacteria dynamics and transport can become increasingly complex when interactions with multiple microstructres or obstacles are present.
Examples are different quasi-2D and 3D microstructured environments such as
micropillar arrays or other porous environments \cite{Creppy2019a,Dehkharghani2019,Scheidweiler2020,Bhattacharjee2019}.

In this work, we combine microfluidic experiments, numerical simulations and geometrical modeling to uncover the physical origin of confinement-dependent edge swimming. We investigate the relationship between the chirality of bacterial trajectories near flat surfaces and their subsequent swimming direction along the edges of rectangular channels.  We show that non-tumbling ("smooth-runner") \textit{E.~coli} exhibit a preferred edge-swimming direction that reverses with increasing confinement. We demonstrate that this reversal originates from a strong confinement dependence of the distribution of incoming angles at which bacteria reach the edges. This mechanism is reproduced by numerical simulations and captured by a geometrical model. Finally, three-dimensional Lagrangian tracking reveals the interplay between the different confining surfaces at the four edges of a rectangular channel. Together, these results provide a framework for understanding how surface-induced chirality and geometrical confinement control bacterial transport along channel edges, with potential implications for targeted transport in lab-on-chip and biomedical applications.

\section*{Results and Discussion}
\label{result}  
   \begin{figure*}[tbh] %
   \centering
   \includegraphics[width=0.95\textwidth]{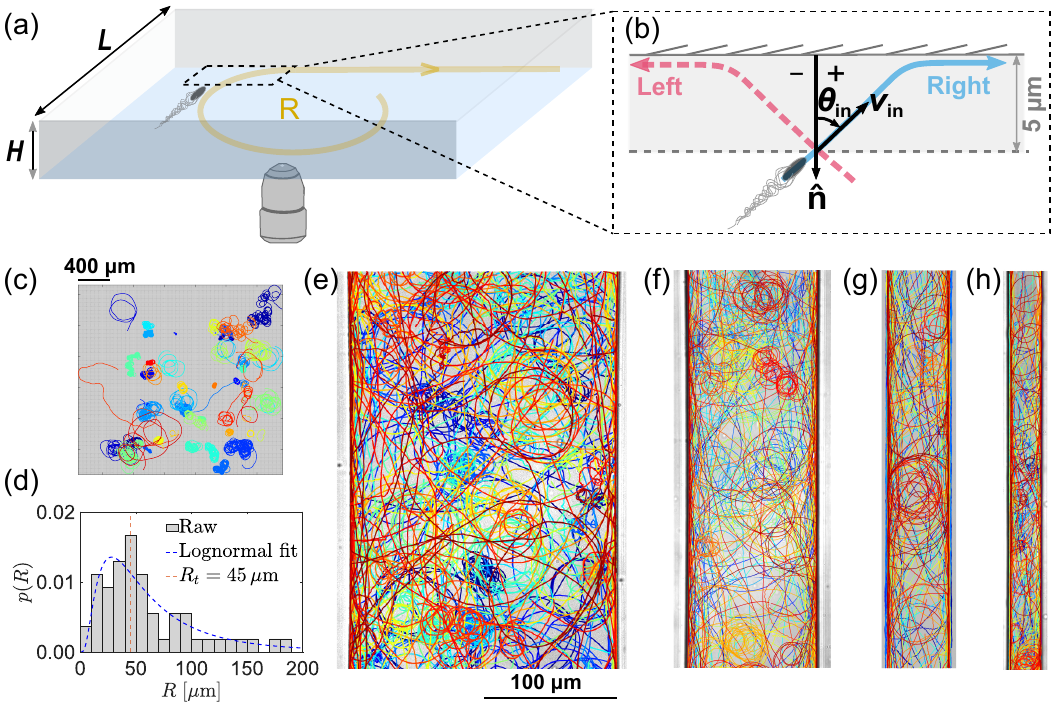}
   \caption{\textbf{Experimental setup and bacterial trajectories.} 
   (a) Schematic illustration of the PDMS microfluidic channel (top view) with rectangular cross-section of constant height ($H \approx 55 \pm 5 \mu m$) and a laterally varying width ($L$).  \textit{E.~coli} trajectories are imaged using an inverted microscope. The yellow trajectory exemplarily illustrates a bacterium starting to swim near the bottom surface (in blue) in a circle of radius $R$ and eventually hitting one of the lateral edges while turning in a right-handed direction until aligning along the edge. (b) A zoom of the incoming event close to the edge quantified by the incoming angle $\theta_{\mathrm{in}}$ and the edge-swimming direction of the bacterium when approaching the edge zone (gray dashed line) of thickness  $5\mu$m. Swimming directions along the edges are defined from the perspective of the approaching bacterium and are denoted as “Left” (red) and “Right” (blue). 
    The inward-pointing normal is denoted by $\mathbf{n}$. %
    The incoming velocity $\mathbf{v}_{\mathrm{in}}$ is averaged over a 0.2-second window starting at the first entry into the edge zone.
   (c) Superimposed trajectories from three-dimensional Lagrangian tracking near the surface in a large unconfined domain.
   (d) Probability density distribution of obtained swimming radii $R$ from experiments.
   (e-h)  Superimposed trajectories of smooth swimmers near the bottom surface for four confinement widths ($L= 206 \pm 2 \mu$m (e), 106 $\pm$ 1 $\mu$m (f), 56 $\pm$ 1$\mu$m (g), and 25 $\pm$ 1$\mu$m (h)). %
   Trajectory colors are used solely to distinguish individual bacteria. 
   }
   \label{Setup_MainObserv}
   \end{figure*}

\subsection*{Experimental system}

   We investigate the swimming of a non-tumbling, smooth-running strain of \textit{E.~coli} in a dilute bacterial suspension confined in straight microfluidic channels of rectangular cross-section with lateral widths L= 25$\pm$1, 56$\pm$1, 106$\pm$1, and 206$\pm$2 $\mu$m, while keeping the channel height constant at H=55$\pm$5$\mu$m (Fig. \ref{Setup_MainObserv}(a)). The channel length is several millimetres, much larger than the channel cross-sectional dimensions. All microchannels were fabricated such that all surfaces in contact with the bacterial suspension were made of PDMS.

   To determine the intrinsic swimming properties of the smooth-runner \textit{E.~coli} bacteria close to a flat surface, we use a three-dimensional Lagrangian tracking technique to record bacterial trajectories within $2~\mu$m of the surface and far from the lateral channel walls. The Lagrangian technique provides long trajectories with high spatial resolution, but limits the number of trajectories that can be acquired. Typical trajectories are shown in Fig.~\ref{Setup_MainObserv}(c), illustrating the expected circular motion together with a slow random drift arising from rotational noise. The trajectories exhibit a broad distribution of trajectory radii, most likely reflecting the variability between individual bacteria \citep{baillou:tel-04470609}. Bacteria swim in clockwise circles when observed from above the surface corresponding to swimming towards the right from the bacteria perspective. The observed circular trajectories are subsequently analyzed to determine the intrinsic swimming properties of the bacteria, namely the trajectory radius $R$, swimming speed $V$ and rotational diffusion coefficient $D_R$ \citep{10.1098/rsif.2025.0857, baillou:tel-04470609, PhysRevE.110.064606}. The trajectory radius is determined from the swimming speed $V$ and angular velocity $\Omega$ according to $R = V/\Omega$. We then use the mode of the experimental histogram to define the typical trajectory radius, $R_t \approx 45~\mu$m (Fig.~\ref{Setup_MainObserv}(d)). From the distribution of individual swimming speeds (see Supplementary Note 1, Fig.~S1(a)), we obtain a mean swimming speed of $28 \pm 1~\mu\mathrm{m\,s^{-1}}$. The rotational diffusion coefficient is obtained from the drift of the circular trajectories, and we again use the mode as the characteristic value, yielding $D_R \approx 0.02~\mathrm{s^{-1}}$ (see Supplementary Note 1, Fig.~S1(b)). Although the distribution is broad, this value is consistent with previous measurements of smooth \textit{E.~coli} swimmers in the bulk \citep{junot2021single,figueroa20203d,Drescher2011,baillou:tel-04470609}. The large spread in $D_R$, observed both here and in the literature, likely reflects the variability between individual bacteria \citep{junot2021single}. Our estimate lies at the lower end of the reported range, which may result from the reduced rotational diffusion close to a solid surface \citep{lisicki2016near,KimKarila}.

Comparing the typical diameter of the circular trajectories with the channel width defines the confinement ratio $\mathcal{C}=2R_t/L$, which ranges from $\mathcal{C} \approx 0.4 - 4$. 
In these confined geometries, bacterial trajectories were recorded within $2~\mu$m of the bottom surface of the channel using inverted fluorescence microscopy, enabling two-dimensional Eulerian tracking of individual cells. This two-dimensional Eulerian tracking allows us to record a large number of individual trajectories and thereby obtain robust statistics. To characterize edge-guided transport, an edge zone with a width of 5$\mu$m adjacent to each lateral wall is defined (gray dashed line in Fig. \ref{Setup_MainObserv}(b)). We analyze the trajectories of bacteria that enter this zone, align with the boundary, and subsequently swim along the edge. Incoming events are identified when bacteria enter the edge zone from the flat surface and subsequently swim along the edge for at least 1 s. A single recorded trajectory may contain several such events.   
   The bacterial orientation is defined from the perspective of the approaching bacterium, characterized by the incoming angle $\theta_{\mathrm{in}}$ (Fig. \ref{Setup_MainObserv}(b)).    
  The sign convention is defined such that $\theta_{\mathrm{in}}=0$ corresponds to motion along the inward normal direction $\mathbf{n}$, whereas positive and negative angles distinguish the two opposite tangential directions along the edge. The subsequent edge-swimming direction (Left or Right, Fig.~\ref{Setup_MainObserv}(b)) is defined from the perspective of the approaching bacterium, regardless of which lateral edge it approaches.  
   Note that swimming to the right from the bacteria perspective corresponds to swimming on the left hand side \cite{diluzio2005escherichia}, when viewing the channel surface from above.

  These two-dimensional measurements, restricted to the bottom surface, are complemented by selected three-dimensional trajectories obtained from Lagrangian tracking, allowing us to explore bacterial motion between the intersecting surfaces forming the channel edges. Detailed experimental procedures and statistical analysis are described in the Methods section.

\subsection*{Computational model}
   To complement the experiments, we employ a minimal computational model based on active Brownian particles undergoing persistent clockwise circular motion with an intrinsic trajectory radius of $R_0$. Each swimmer moves in two dimensions with a constant self-propulsion speed $v_0$ while its orientation evolves under a constant angular velocity $\Omega_0= v_0/R_0$ \cite{VanTeeffelen2008}. The motion is subject to rotational diffusion with rotational diffusion coefficient $D_r$, defining the rotational Péclet number 
$\mathrm{Pe}_{\Omega}=\frac{\Omega_0}{D_r}=\frac{v_0}{R_0D_r}$ which characterizes the effect of rotational noise on the circular trajectories.   

   The particles are confined between two parallel lateral walls separated by a distance $L$. The confinement parameter is consequently defined as $\mathcal{C}=2R_0/L$ in the simulations. Hard-wall exclusion prevents particles from crossing the channel boundaries.  To account for the experimental fact that bacteria do not follow circles but swim straight when approaching the edges, we introduce in the simulations a near-wall region of width $\varepsilon$, in which the deterministic angular velocity is turned off, while rotational fluctuations remain active (see Methods). A second Peclet number, $\mathrm{Pe}_{\varepsilon}=\frac{v_0}{ \varepsilon D_r}$, characterizes the orientational fluctuations within this near-wall region. Particles therefore reorient diffusively near the wall and swim along it. Upon leaving the near-wall region, the intrinsic clockwise rotation is restored.

  For the simulations, we use values obtained from the experiments, with $v_0=25~\mu$m/s, $D_r=D_R=0.02~\mathrm{s}^{-1}$ (unless stated otherwise) and $\varepsilon=5~\mu$m kept fixed, while $R_0$ and $L$ are varied over the experimental range. For the typical experimental radius $R_0=R_t=45~\mu\mathrm{m}$, the corresponding rotational Péclet number is $\mathrm{Pe}_{\Omega}\sim 28$, while  $\mathrm{Pe}_{\varepsilon} \sim 250$.
  Since $\mathrm{Pe}_{\Omega} \gg 1$, circular trajectories are only weakly perturbed by rotational noise, which nevertheless leads to a slow diffusive drift of their centers

  \begin{figure*}[tbh] %
  \centering
  \includegraphics[width=1.0\textwidth]{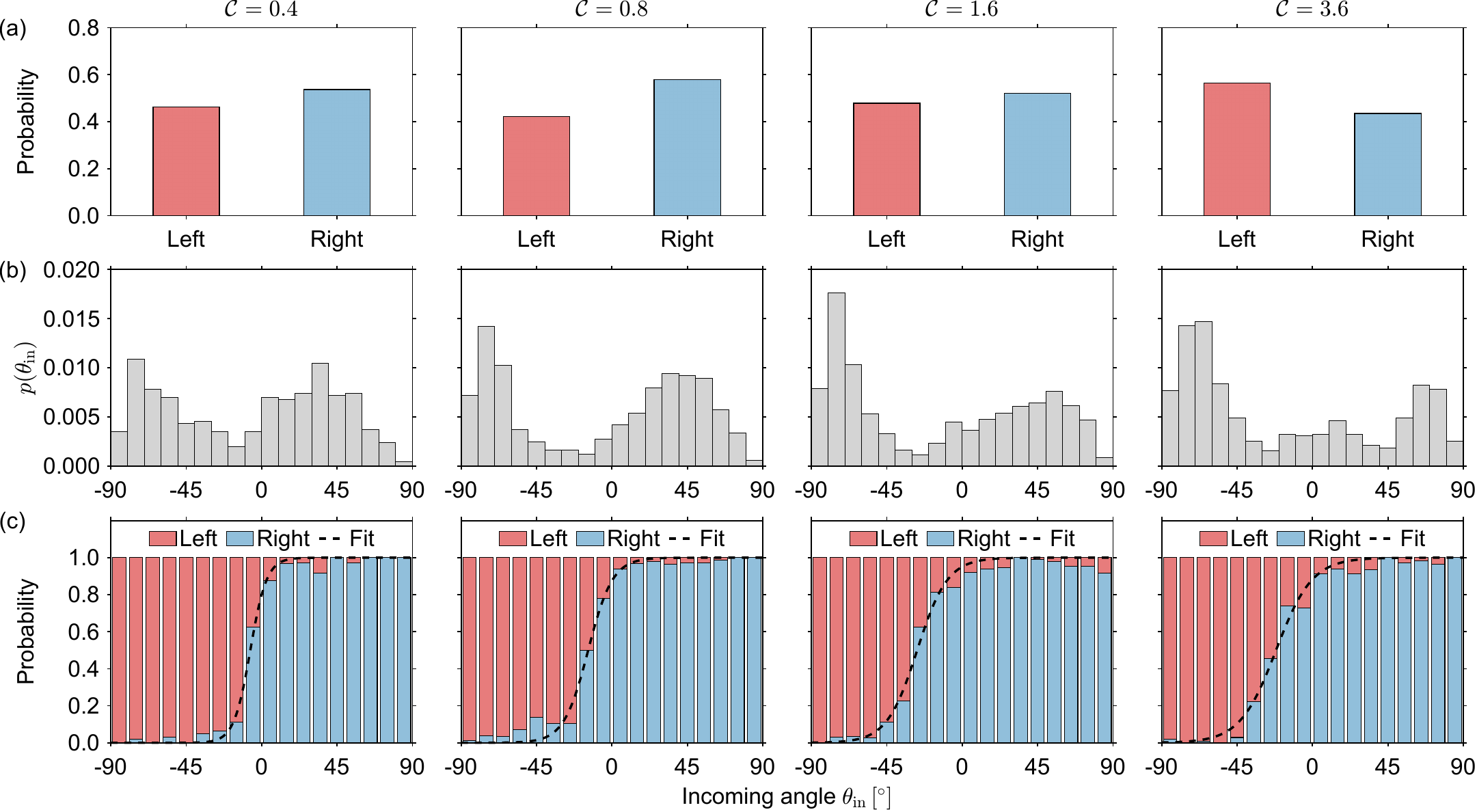}
  \caption{\textbf{Effect of confinement and incoming angle on edge-swimming direction in experiments.}
Columns correspond to increasing confinement, from left to right:
$L=206$, $106$, $56$ and $25~\mu$m, corresponding to
$\mathcal{C}=0.4$, $0.8$, $1.6$ and $3.6$, respectively.
(a) Probability of swimming to the left (red) or to the right (blue)
upon arrival in the edge zone.
(b) Probability density distribution of the incoming angle $\theta_{\mathrm{in}}$.
(c) Probability of leftward and rightward edge swimming as a function
of $\theta_{\mathrm{in}}$.
The dashed black curves in (c) are fits to the probability of rightward
swimming using
$\phi(\theta_{\mathrm{in}})=\frac{1}{2}
\left(1+\tanh\!\left[(\theta_{\mathrm{in}}-\theta_{\mathrm{c}})
 /\Delta\theta\right]\right)$,
with fitting parameters
$\theta_{\mathrm{c}}=-6.8^\circ$, $-14.2^\circ$, $-26.9^\circ$
and $-21.8^\circ$, and
$\Delta\theta=9.8^\circ$, $14.6^\circ$, $18.1^\circ$
and $21.6^\circ$, respectively.
} 
  \label{fig2Anke}
  \end{figure*}

\subsection*{Bacterial edge swimming direction reversal under confinement}\label{Main_Observ}

The effect of lateral confinement on bacterial trajectories is first illustrated qualitatively in Fig.~\ref{Setup_MainObserv}(e--h), which shows superimposed trajectories of hundreds of \textit{E.~coli} cells near the bottom surface for four different channel widths. In the less confined geometries (Fig. \ref{Setup_MainObserv}e, f), circular clockwise trajectories, including full circles, are found near the surface, and the trajectories near the edges are observed to be parallel with the lateral walls. The large distribution of radii is clearly visible. In the medium-sized channel (Fig. \ref{Setup_MainObserv}g), circular trajectories are still present; however, they start to be confined by the narrow channel walls with fewer full circles to be seen. In the narrowest channel (Fig. \ref{Setup_MainObserv}h), nearly no full circles can be observed, and trajectories consist only of short circular arcs.

    Interestingly, we find that in the less confined geometries \textit{E.~coli} preferentially swim to the right, from the perspective of the approaching bacterium  (\ref{Setup_MainObserv}b) after aligning with the edges  (Fig. \ref{fig2Anke}(a)). This rightward preference aligns with the intrinsic chiral circular swimming direction (clockwise rotation) at the flat surfaces. In comparison, the edge-swimming direction shows no clear preference in the medium-sized geometry (Fig. \ref{fig2Anke}(a). However, in the most confined geometry, the preference of the edge-swimming direction reverses to the left, which is opposite to the intrinsic chiral swimming direction of \textit{E.~coli} near the flat surfaces (Fig. \ref{fig2Anke}(a).

   Figure \ref{fig2Anke}(b) shows the distributions of the incoming angle $\theta_{\mathrm{in}}$ for the four channel widths investigated experimentally.  
   For all confinements, the distributions are bimodal, with one peak at negative angles and a second at positive angles, while bacteria rarely approach the wall nearly perpendicular ($\theta_{\mathrm{in}}\approx0$).  As confinement increases, however, the distribution becomes progressively asymmetric: the probability of positive incoming angles decreases, whereas that of negative angles increases. This trend culminates in the narrowest channel, where the positive peak nearly disappears, and a pronounced maximum develops around $\theta_{\mathrm{in}}\approx-80^\circ$. The incoming-angle distribution is therefore strongly governed by the degree of confinement.

Intuitively, bacteria approaching the edge with an orientation towards the right are expected to swim to the right along the edge, whereas bacteria approaching with an orientation towards the left are expected to swim to the left which we confirm in Fig.~\ref{fig2Anke}~(c) for the four channel geometries.  
 The transition between the two edge-swimming directions is gradual, with bacteria approaching nearly perpendicular to the wall exhibiting a finite probability of swimming in either direction. In addition, the transition is not centered around $\theta_{\mathrm{in}}=0$, but is shifted towards small negative angles $\theta_c$ between approximately $-5^\circ$ and $-25^\circ$ (see Fig.~\ref{fig2Anke}~(c). It should be noted that, in rare cases, bacteria approaching the edge while clearly oriented towards the right eventually swim towards the left, and vice versa. Such events are most likely due to interactions between bacteria or small imperfections of the channel surface or edges, rather than to the confinement-induced mechanism investigated here.

 We can fit the probability curves with
$
\phi(\theta_{\mathrm{in}})=\frac{1}{2}\left(1+\tanh\!\left[(\theta_{\mathrm{in}}-\theta_{\mathrm{c}})/ \Delta\theta\right]\right),
$
   where $\Delta\theta$ characterizes the width of the transition and $\theta_{\mathrm{c}}$ its midpoint (the corresponding fit parameters are given in the figure legends). Despite some scatter, both fitting parameters vary only weakly across the four geometries, indicating that the relationship between incoming angle and edge-swimming direction is essentially independent of confinement.

   A key reason for the finite width of the transition originates from rotational diffusion $D_R$ occurring within the edge zone, which modifies the bacterial orientation before the edge is reached. The contribution to the width $\Delta \theta$ steming from rotational diffusion alone can be approximated as a function of the edge-zone Péclet number as
$
\Delta \theta \approx \arccos\left(\exp\left(-\text{Pe}_{\varepsilon}^{-1}\right)\right)
$, see also Supplementary Fig.~S2.

A second reason related to both the width $\Delta \theta$ and 
the small shift of the transition towards negative angles, $\theta_c<0$, stems,
 unlike in the numerical model, from the intrinsic circular motion of bacterial trajectories which is not completely screened within the edge zone. Consequently, trajectories remain weakly circular while approaching the edge, leading to the observed bias values $\theta_c<0$. Indeed, a simple geometric argument using swimming radius $R_t=45\mu m$ leads to a deviation towards negative angles for clockwise circling trajectories of  $\theta_c \approx -\arctan(\epsilon/R_t) \approx -6^\circ$, on the same order of magnitude as observed experimentally. Finally, the broad distribution of trajectory radii $p(R)$ further broadens the transition  between left- and right-swimming bacteria. \\

Furthermore, bacteria only rarely approach the wall nearly perpendicularly, so that the broad transition between left and right swimming has only a negligible influence on the overall edge-swimming direction.

\begin{figure}[t] %
    \centering
    \includegraphics[width=0.45\textwidth]{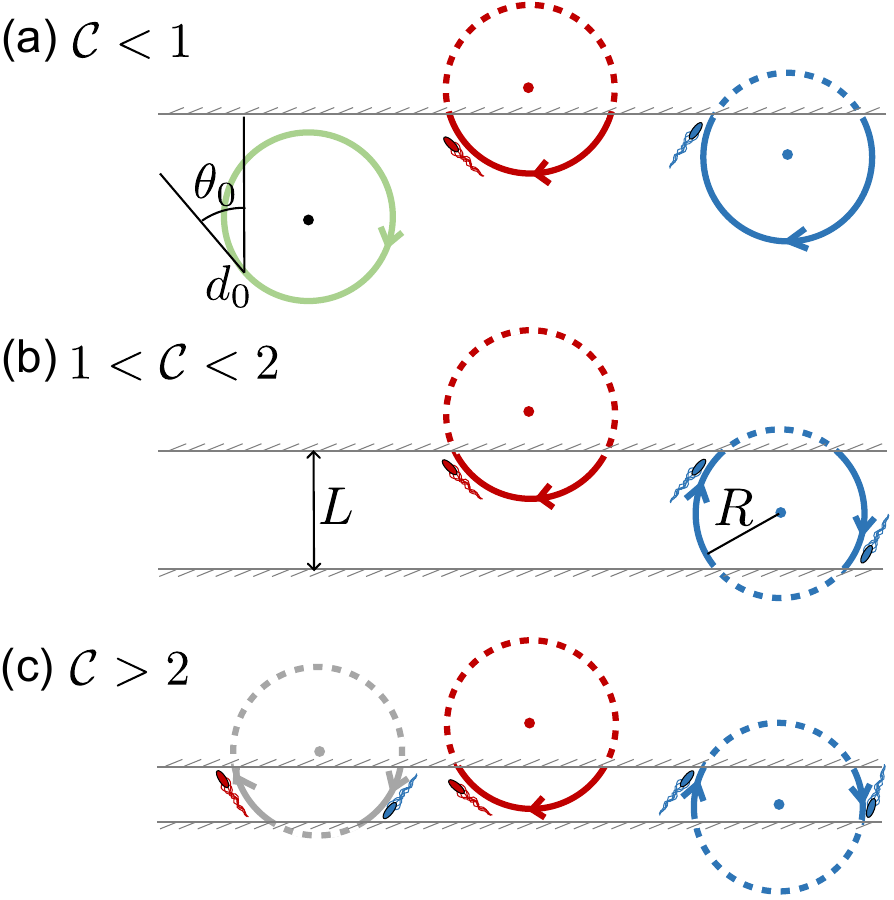}%
   \caption{\textbf{Geometric origin of confinement-dependent incoming orientations.}
   Bacteria follow clockwise circular trajectories of radius $R$ between two edges separated by a distance $L$,
   starting at distance $d_0$ and angle $\theta_0$ from the hitting edge.
   Solid and dashed arcs indicate portions of the circular trajectories inside and outside the channel, respectively. Colors indicate right-facing (blue), left-facing (red), both incoming orientation (gray), or no edge encounter (green).
   (a) Weak confinement ($\mathcal{C}<1$): trajectories can intersect at most one edge, favoring right-facing incoming orientations. 
   (b) Moderate confinement ($1<\mathcal{C}<2$): trajectories can intersect both edges, reducing the right-facing bias and eventually reversing it.
   (c) Strong confinement ($\mathcal{C}>2$): left-facing incoming orientations are favored, but the bias gradually weakens with increasing confinement. 
   }
   \label{fig:Sketch_Mechanism}
\end{figure}

\subsection*{Geometrical picture} 
\label{subsection:geometry_intuition}

To understand 
the effect of the confinement, 
we first introduce a noise-free deterministic picture, considering perfectly circular clockwise trajectories of radius $R$ confined between two edges separated by a channel width $L$ (see Fig.~\ref{fig:Sketch_Mechanism} and similar considerations in Ref.~\cite{Yue2026}), with the confinement parameter defined as $\mathcal{C}=2R/L$. In general, the initial lateral position 
between the edges and the initial orientation determine whether a circular trajectory intersects an edge and, if so, determines the corresponding incoming angle $\theta_{\mathrm{in}}$. 
In the sketch, solid arcs denote portions of circular trajectories lying within the physical domain, whereas dashed arcs represent their hypothetical continuation outside the channel. All initial positions along a given solid arc lead to the same incoming angle $\theta_{\mathrm{in}}$ which hence determine the swimming direction to the left or right.

Let us first consider weakly confined trajectories, $\mathcal{C}<1$, as illustrated in Fig.~\ref{fig:Sketch_Mechanism}(a). In this regime, a circular trajectory can intersect at most one edge. Whether a bacterium reaches the edge facing towards the right or the left is determined by the position of the virtual center of its circular trajectory.
A center located inside the channel (blue) leads to a right-facing incoming orientation, whereas a center located outside the channel (red) leads to a left-facing incoming orientation. If the center lies more than $R$ away from either edge, no edge interaction occurs (green). The solid arc associated with right-facing incoming orientations (blue) is longer than that associated with left-facing incoming orientations (red), qualitatively indicating an overall bias towards right-facing incoming orientations and, consequently, rightward edge swimming.

For $\mathcal{C}>1$, the trajectories become moderately confined, as illustrated in Fig.~\ref{fig:Sketch_Mechanism}(b). A circular trajectory can now intersect both edges, and every trajectory, regardless of its initial condition, eventually reaches an edge. As long as the channel width remains larger than the trajectory radius, $\mathcal{C}<2$, the position of the virtual center still fully determines whether a bacterium reaches the edge facing towards the right or the left. Note that circular trajectories can now have their virtual centers outside the channel on either side, although only one such configuration is shown in Fig.~\ref{fig:Sketch_Mechanism}(b). For trajectories reaching the edge facing towards the right (%
blue), however, the corresponding circle now intersects both edges, reducing the fraction of the circular trajectory lying within the physical domain, 
and thereby reducing the range of initial conditions leading to a right-facing incoming orientation. This geometrical effect explains the progressive shift from right- to left-swimming bacteria as the channel width decreases.

When $\mathcal{C}>2$, the trajectories become strongly confined (Fig.~\ref{fig:Sketch_Mechanism}(c)). The arc lengths associated with left-facing incoming orientations remain, on average, longer than those associated with right-facing orientations. However, trajectories whose virtual centers lie outside the channel 
can now also reach an edge with a right-facing orientation (gray), depending on the exact position of
the center of the circle. 
Overall, the geometry remains biased towards left-facing incoming orientations, but this bias slowly weakens as confinement increases further.

\begin{figure*}[tbp] %
   \centering
   \includegraphics[width=1\textwidth]{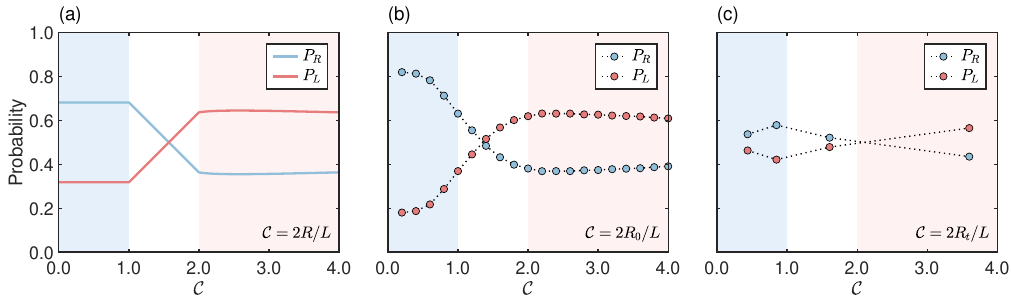}
   \caption{\textbf{Confinement dependence of left- and rightward edge-swimming probabilities.} Throughout the figure, $P_R$ (blue) and $P_L$ (red) denote the probabilities of rightward and leftward edge swimming. Blue, white, and red backgrounds indicate the weak, moderate, and strong confinement regimes, corresponding to a confinement ratio $\mathcal{C}$ below $1$, between $1$ and $2$, and above $2$, respectively.
   (a) Predictions of the geometrical model for deterministic clockwise circular trajectories of radius $R$, as a function of confinement $\mathcal{C}=2R/L$.
   (b) Corresponding probabilities obtained from numerical simulations including rotational noise, for a fixed trajectory radius $R_0$ and varying channel width $L$, as a function of $\mathcal{C}=2R_0/L$. The simulation time is $10^2$ seconds using $10^5$ initially uniformly distribued bacteria.
   (c) Experimental probabilities obtained for the four channel widths, plotted as a function of $\mathcal{C}=2R_t/L$, where $R_t$ is the typical trajectory radius measured experimentally.
   In all three cases, increasing confinement leads to a transition from preferential rightward to preferential leftward edge swimming.
   }
   \label{fig6}
   \end{figure*}

Assuming uniformly distributed initial positions and orientations at the surface, 
the probabilities $P_L$ and $P_R$ of swimming to the left and right (Fig.~\ref{fig6}(a)),  can be calculated analytically, considering perfectly circular trajectories of a single radius in the absence of noise, separately for the three regimes (see Methods and similar considerations in Ref.~\cite{Yue2026}). Based on the experimental observations discussed above, we identify the edge-swimming direction with the sign of the incoming angle.

For weak confinement, $\mathcal{C}<1$, the probability of rightward swimming is approximately twice that of leftward swimming, and independent of $\mathcal{C}$,
\begin{equation}
\begin{aligned}
P_L &= \frac{1}{\pi} \approx 0.318, \\
P_R &= 1-P_L = (\pi-1)P_L \approx 2.142 P_L \approx 0.682 \, .
\label{eq:initial_state_case1_2}
\end{aligned}
\end{equation}

For moderate confinement, $1<\mathcal{C}<2$, the geometry of the edge encounters becomes dependent on $\mathcal{C}$. We obtain for the right ward swimming probability
\begin{equation}
    P_R = 1-\frac{\mathcal{C}}{\pi},
\end{equation}
which decreases linearly with increasing $\mathcal{C}$ and falls below $1/2$ at the critical confinement
\begin{equation}
    \mathcal{C}_{\mathrm{crit}}
    = \frac{\pi}{2} \approx 1.57.
\end{equation}
Above this value, $P_R<P_L$, corresponding to a reversal of the preferred edge-swimming direction from right to left, as shown in Fig.~\ref{fig6}(a).

In the strongly confined regime, $\mathcal{C}>2$, leftward swimming remains favored, although the bias slowly weakens with increasing confinement. In the limit of very strong confinement, the bias eventually vanishes, with $P_L/P_R \rightarrow 1$ as $\mathcal{C} \rightarrow \infty$.

   In line with the geometrical considerations above, we perform simulations starting from uniformly distributed initial positions and orientations, now including rotational noise ($D_r=0.02~\mathrm{s^{-1}}$). The trajectory radius $R_0=45\mu m$ is kept fixed, while the channel width $L$ is varied to explore different confinements $\mathcal{C}=2R_0/L$. Left- and right-facing incoming orientations are determined upon entry into the edge region, at a distance $\varepsilon=5~\mu\mathrm{m}$ from the edges. The resulting probabilities $P_L$ and $P_R$ are shown in Fig.~\ref{fig6}(b).

   Overall, the simulations reproduce the behavior predicted by the geometrical model, including the transition from preferential rightward to leftward swimming. The crossover occurs at $\mathcal{C}\approx1.4$, in good agreement with the deterministic prediction of $\pi/2\approx1.57$, considering that the finite edge region effectively increases the confinement in the simulations. The main difference from the deterministic prediction is observed at weak confinement, where $P_R$ is substantially higher and increases further as $\mathcal{C}$ decreases. This difference can be attributed to rotational noise. Circular trajectories whose centers lie more than $R_0$ from either edge never reach an edge in the deterministic model, whereas rotational diffusion causes these trajectories to drift and eventually enter the edge region, predominantly with a right-facing orientation, leading to a larger value of $P_R$. Consequently, the limiting values of $P_L$ and $P_R$ as $\mathcal{C}\rightarrow0$ depend on the total simulation time, (see also Supplementary Fig.~S3).

The experimental results presented in Fig.~\ref{fig2Anke}(a) are replotted in Fig.~\ref{fig6}(c) as a function of confinement $\mathcal{C}=2R_t/L$, allowing direct comparison with the geometrical model and simulations. Despite quantitative differences, the experiments show the same overall behavior. At weak confinement, rightward edge swimming is favored, while the two directions become nearly equally probable at intermediate confinement. At the strongest confinement, the preference reverses and leftward edge swimming becomes dominant. However, the rightward bias at weak confinement is substantially weaker than predicted by the geometrical model, and the discrepancy is even larger compared with the simulations including rotational noise.
The broad distribution of trajectory radii in the experiments, which is absent from both models, could contribute to this discrepancy. Such a distribution is expected to smooth the transition between right- and leftward swimming with confinement, but does not obviously explain the reduced rightward bias in the weakly confined regime. As we discuss below, this discrepancy can be understood in light of the nonuniform distribution of initial conditions.

\subsection*{Influence of initial conditions} 
\label{InitialCondition}

   \begin{figure*}[tp] %
   \centering
   \includegraphics[width=0.8\textwidth]{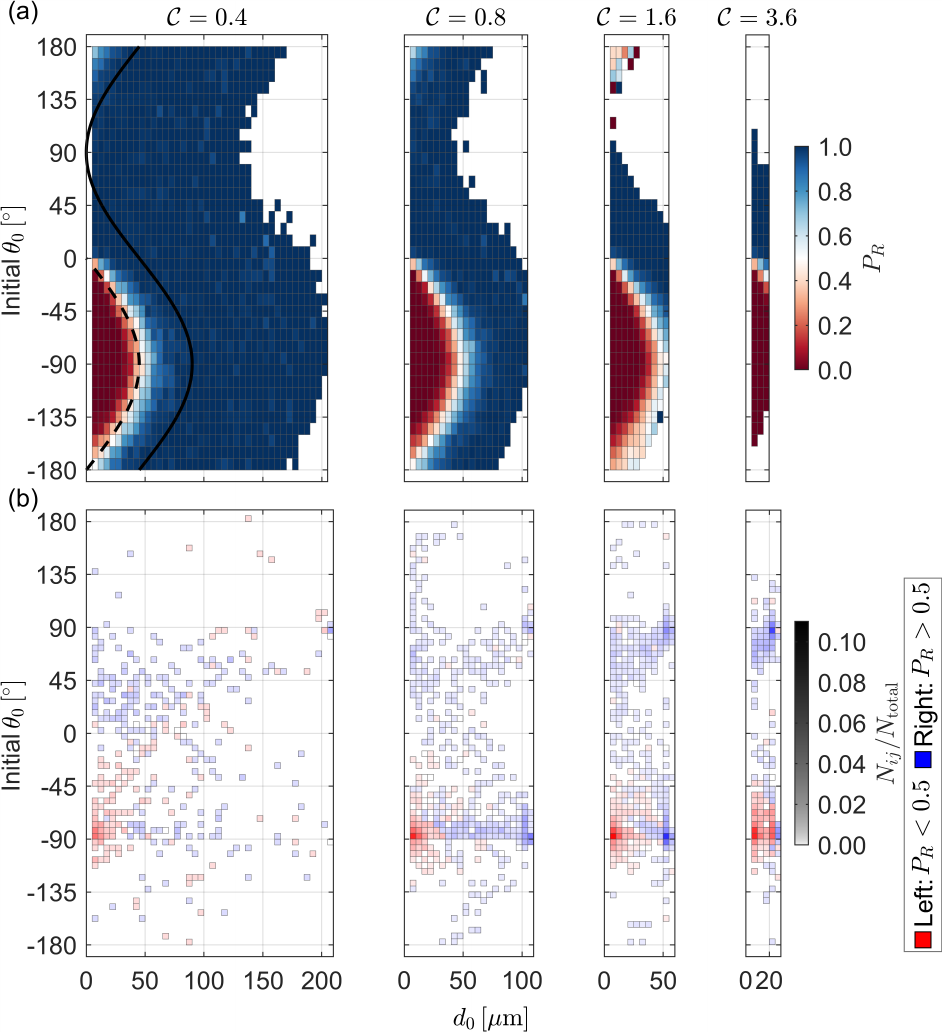}
\caption{\textbf{Edge-swimming direction as a function of initial conditions.}
(a) Probability of swimming towards the right obtained from simulations 
including rotational noise, for increasing confinement, together with 
predictions of the deterministic geometrical model (black curves).
initial conditions are characterized by the initial orientation $\theta_0$ 
and distance $d_0$ from the edge subsequently reached.
White regions correspond to initial conditions from which the edge is not 
reached within the simulation time.
For each channel width the simulation time is $10^3$ seconds using $10^5$ initially uniformly distributed bacteria.
(b) Experimentally preferred edge-swimming direction as a function of 
initial conditions. Blue ($P_\mathrm{R}>0.5$) and red 
($P_\mathrm{R}<0.5$) indicate preferential swimming towards the right 
and towards the left, respectively.
Color opacity reflects the normalized population of incoming events in each 
bin, using a square-root scaling to enhance the visibility of less 
populated bins. Specifically, the opacity is given by 
$\alpha=[(N_{ij}/N_{\mathrm{total}})/\phi_{\mathrm{ref}}]^{1/2}$, 
with $\phi_{\mathrm{ref}}=0.11$.
   }
   \label{fig_initial_conditions_Anke}
   \end{figure*}
   
To gain further insight into the origin of the confinement-dependent edge-swimming direction, we investigate how the initial condition of a bacterium determines its subsequent direction of swimming along the edge. The initial condition is characterized by the distance $d_0$ from the edge subsequently reached and the initial orientation $\theta_0$ (Fig.~\ref{fig:Sketch_Mechanism}~(a) for definitions). Figure~\ref{fig_initial_conditions_Anke} shows maps of the preferred edge-swimming direction in this initial-state space for increasing confinement, with red and blue indicating preferential swimming towards the left and towards the right, respectively. The overall edge-swimming probabilities thus depend on both the structure of these maps and the distribution of initial conditions within them.

Figure~\ref{fig_initial_conditions_Anke}~(a) shows the probability of swimming towards the right for each initial condition, obtained from simulations including rotational noise ($D_r=0.02~s^{-1}$), together with the predictions of the deterministic geometrical model (black curves).

We first consider the weakly confined limit, where trajectories reaching a given edge are unaffected by the presence of the opposite edge. The geometrical model yields two boundaries in the initial-state space. The solid curve, $d_0=R(1-\sin\theta_0)$, corresponds to trajectories reaching the edge tangentially and separates initial conditions leading to an edge encounter from those that do not. The dashed curve, $d_0=-R\sin\theta_0$, corresponds to trajectories reaching the edge perpendicularly and separates initial conditions leading to swimming towards the left and towards the right.

For positive initial orientations ($\theta_0>0$), bacteria either reach the edge and swim towards the right or never reach it. In particular, for $\theta_0=90^\circ$, the circular trajectory never approaches the edge. For negative initial orientations ($\theta_0<0$), bacteria can reach the edge from larger initial distances and the subsequent swimming direction depends on $d_0$. This is best illustrated for $\theta_0=-90^\circ$: bacteria starting at $d_0<R$ subsequently swim towards the left, those starting at $R<d_0<2R$ towards the right, and those starting at $d_0>2R$ never reach the edge.

Increasing confinement modifies the initial-state map in two ways. First, the opposite edge progressively truncates the accessible initial-state space, removing predominantly initial conditions leading to swimming towards the right. Second, some trajectories originating within the channel that would otherwise reach the edge under consideration now encounter the opposite edge first. This further reduces the region leading to swimming towards the right, particularly for positive initial orientations. Together, these two geometrical effects explain the increasing preference for swimming towards the left with confinement. At sufficiently strong confinement, the region leading to swimming towards the left is also progressively truncated, and the two swimming directions become equiprobable in the limit of infinitely strong confinement.

Rotational noise blurs the sharp boundaries predicted by the geometrical model. More importantly, the slow stochastic drift of the circular trajectories considerably extends the region of edge-reaching initial conditions towards the channel center, predominantly favoring swimming towards the right. The extent of this additional region depends on the simulation time, explaining the stronger preference for swimming towards the right observed in the simulations at weak confinement (Fig.~\ref{fig6}(b)).

Figure~\ref{fig_initial_conditions_Anke}(b) shows the corresponding experimental maps, obtained by identifying the initial conditions $(d_0,\theta_0)$ associated with each incoming event (see Methods and Supplementary Note 2 for details). The experimental maps reproduce the overall structure observed in the simulations, albeit with more scatter due to the distribution of trajectory radii and limited statistics. Some deviations may also reflect effects not captured by the model, such as bacterial collisions or imperfections in the channel geometry.

An important observation is that the initial conditions are far from uniformly distributed, as indicated by the color transparency (see also Supplementary Note 2). The overall swimming probabilities thus depend not only on the relative extent of the red and blue regions but also on their respective populations. This nonuniform distribution reflects the preceding dynamics of the bacteria within the channel, including their accumulation and alignment along edges~\cite{figueroa2015living}.

The pronounced accumulation close to the approached edge around $\theta_0\simeq-90^\circ$ results from the chirality of the trajectories: bacteria detaching with this orientation curve back towards the same edge, whereas those detaching with $\theta_0\simeq+90^\circ$ move away from it. The resulting enhanced population of the red region increases $P_L$, explaining the weaker preference for swimming towards the right observed experimentally at weak confinement. As confinement increases, bacteria moving away from the opposite edge can also reach the approached edge, leading to an additional accumulation around $\theta_0\simeq-90^\circ$ close to the opposite edge. This enhanced population of the blue region increases $P_R$, partially compensating for the first effect.

   \begin{figure*}[tp]
   \centering
   \includegraphics[width=1.0\textwidth]{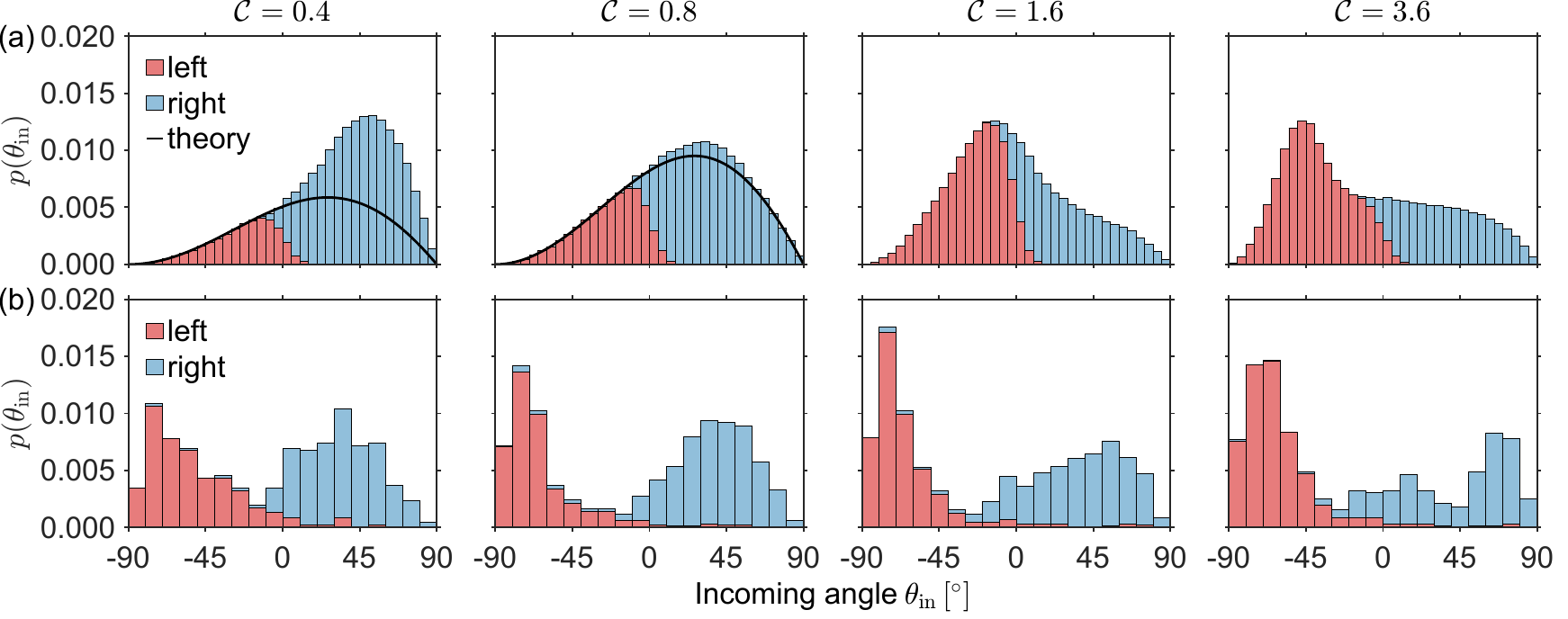}
\caption{\textbf{Incoming-angle distributions for increasing confinement.}
(a) Probability density distributions obtained from simulations until first encounter, simulated for up to $10^2$ seconds, including 
rotational noise, starting from $10^5$ uniformly distributed initial positions 
and orientations. Analytical predictions for 
$\mathcal{C}<1$ are shown as black curves, rescaled by factors of 0.58 and 0.94 
for $\mathcal{C}=0.4$ and $\mathcal{C}=0.8$, respectively.
(b) Corresponding experimental distributions (same data as in 
Fig.~\ref{fig2Anke}(b), distinguishing the two edge-swimming directions).
In both panels, red and blue indicate the contributions of bacteria 
subsequently swimming towards the left and towards the right, 
respectively. 
} 
   \label{fig:incoming_angle_distributions_Anke}
   \end{figure*}

Figure~\ref{fig:incoming_angle_distributions_Anke}(a) shows the 
incoming-angle distributions obtained from the geometrical model 
and simulations with uniformly distributed initial conditions.
In the absence of rotational noise, the distribution can be 
calculated analytically for $\mathcal{C}<1$:

\begin{equation}
    p(\theta_\mathrm{in}) = \left( \frac{\theta_\mathrm{in}}{\pi} + \frac 1 2 \right)\cos\theta_\mathrm{in}
    \label{eq:p-in-ana}
\end{equation}
For $\mathcal{C}=0.8$, the simulations including rotational noise 
are in very good agreement with the analytical prediction.
For $\mathcal{C}=0.4$, however, the simulations show a substantially 
larger contribution of positive incoming angles, consistent with 
the extension of the region of edge-reaching initial conditions 
discussed above. The analytical distributions are rescaled by 
factors of 0.58 and 0.94 for $\mathcal{C}=0.4$ and $\mathcal{C}=0.8$, 
respectively, to account for the additional trajectories reaching 
the edge through rotational diffusion. While in the deterministic 
model bacteria either reach an edge within one circular revolution 
or never reach it, rotational noise allows additional trajectories 
to reach the edge at longer times. The rescaling factors indicate 
that approximately 42\% and 6\% of the edge encounters for 
$\mathcal{C}=0.4$ and $\mathcal{C}=0.8$, respectively, can be 
attributed to rotational noise. The deterministic hitting probability 
is given by $P_h=2R_0/(L-2\epsilon)$ (see Methods), yielding respective values 
of 0.46 and 0.94 for $\mathcal{C}=0.4$ and $\mathcal{C}=0.8$. 
Combining these probabilities with the rescaling 
factors, we find that within the simulation time of 
$100~\mathrm{s}$, all bacteria reach an edge for $\mathcal{C}=0.8$, 
whereas about 21\% do not reach an edge for $\mathcal{C}=0.4$. 
These fractions depend on the simulation time.

Comparison with the experimental incoming-angle distributions 
(Fig.~\ref{fig:incoming_angle_distributions_Anke}(b)) shows good 
agreement in the evolution of the peak at positive incoming angles, 
whose amplitude progressively decreases with increasing confinement. 
The main difference is the more pronounced experimental peak at 
negative incoming angles, around $\theta_\mathrm{in}\simeq-80^\circ$. 
This is consistent with the nonuniform distribution of initial conditions 
discussed above, and in particular with the pronounced accumulation 
close to the approached edge around $\theta_0\simeq-90^\circ$.

\subsection*{Three-dimensional contributions to edge transport}
\label{3D_transport}

   \begin{figure*}[tp] %
   \centering
   \includegraphics[width=0.8\textwidth]{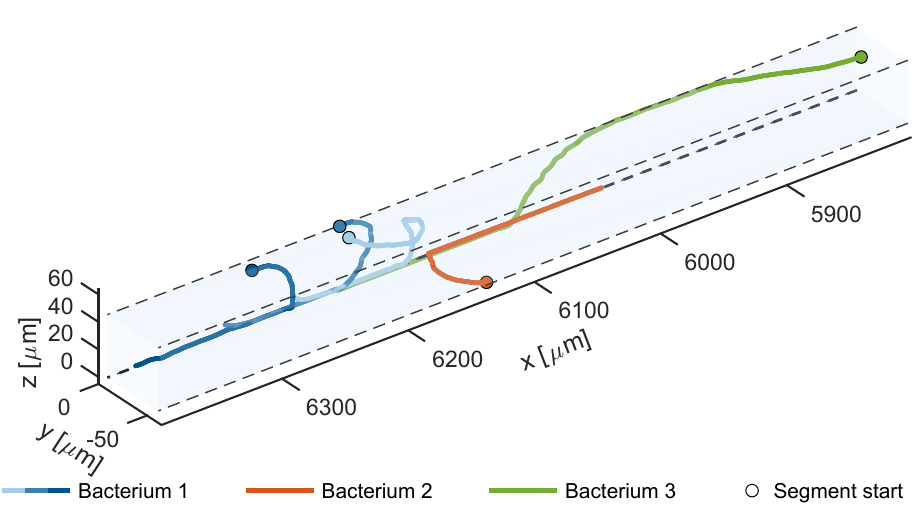}
   \caption{\textbf{Three-dimensional bacterial trajectories approaching 
a common channel edge.}
Selected trajectory segments from three individual bacteria illustrate 
approaches from different channel surfaces followed by swimming along 
the same edge. The channel width and height are 
$L=56\pm1~\mu\mathrm{m}$ and $H=55\pm5~\mu\mathrm{m}$, respectively.
Colors identify individual bacteria, with lighter to darker shades 
indicating successive segments. Circles mark segment starts.
Nearby edge-arrival positions retain their original $x$ coordinates, 
while distant segments are translated along $x$ for clarity, 
preserving trajectory shapes and $y,z$ coordinates.
Pale blue surfaces and dashed lines indicate the inferred channel geometry.
  }
   \label{fig:1Edge_2Planes_3D_Sketch}
   \end{figure*}

So far, in this work we have considered trajectories approaching an edge from a single surface. In a three-dimensional channel, however, bacteria can reach the same edge from either of the two intersecting surfaces. This is directly illustrated by the 3D trajectories shown in Fig.~\ref{fig:1Edge_2Planes_3D_Sketch}, where bacteria swimming close to the bottom or side surface approach their common edge from different directions before subsequently swimming along it. The trajectories thus highlight that edge transport in a three-dimensional channel results from the combined contributions of bacteria arriving from both surfaces.

Interestingly, because the two surfaces are perpendicular, equivalent orientations defined locally on the two surfaces do not translate into the same swimming direction along the common edge. A right-facing trajectory approaching from one surface leads to swimming towards the right along the edge, whereas a right-facing trajectory approaching from the perpendicular surface corresponds to swimming towards the left. For two equivalently confined surfaces, the directional biases generated on the two surfaces would therefore tend to compensate each other.

The confinement experienced on each surface can, however, be used to independently bias the orientation with which bacteria reach the common edge. This opens the possibility of choosing the confinement associated with each surface such that the two contributions reinforce rather than compensate each other. For example, the bottom surface could remain weakly confined, favoring right-facing arrival, while stronger confinement on the perpendicular side surface favors left-facing arrival. Owing to the different orientations of the two surfaces, these opposite local biases can translate into swimming in the same direction along their common edge. Asymmetric confinement in the two dimensions could thus provide a geometrical strategy to enhance directional edge transport.

\section*{Conclusions}
\label{discssion}

Our results show that geometrical confinement can select and reverse 
the direction of bacterial transport along channel edges without 
changing the intrinsic chirality of the bacteria or their local 
interaction with the edge. This reversal arises from the geometrical 
selection of trajectories reaching the edge and the resulting 
modification of the incoming-angle distribution. The agreement between 
experiments, simulations, and the geometrical model identifies the 
ratio between the chiral trajectory diameter and the channel width, 
$\mathcal{C}=2R/L$, as the governing geometrical parameter. 
Our results thus provide a geometrical interpretation of the preferential 
swimming on the right-hand side of the channel observed under certain 
experimental conditions in Ref.~\cite{DiLuzio2005}.

Rotational noise modifies the magnitude of the directional bias 
without suppressing the confinement-induced reversal. The generally 
weaker bias observed experimentally can be understood in light of 
the nonuniform distribution of initial conditions, which results from 
the preceding bacterial dynamics within the channel.

The three-dimensional channel geometry offers an additional degree 
of freedom for controlling directional transport. Bacteria approaching 
a common edge from two intersecting surfaces can generate opposing 
directional biases. Asymmetric confinement in the two transverse 
dimensions could instead make these contributions reinforce each 
other, providing a geometrical strategy to enhance directional 
edge transport. More generally, the mechanism identified here relies 
on the coupling between chiral motion and geometrical confinement 
and may therefore extend to other chiral microswimmers, offering 
a passive means of controlling their transport without externally 
imposed fields.

Our approach could be extended to more complex geometries, including 
curved surfaces and arrangements of multiple obstacles, where 
detachment from one surface and subsequent arrival at another could 
be exploited to guide bacterial transport. Another interesting 
perspective is the interplay between geometrical confinement and 
external fluid flow. Both the modification of near-surface swimming 
dynamics by flow~\cite{Mathijssen2019} and the additional chirality 
arising from flow-shape coupling~\cite{Marcos2012,Jing2020} are 
expected to influence directional transport along edges
~\cite{Figueroa-Morales2015}.

\section*{Methods}    %
\label{Methods}

\subsection*{Bacterial strain}  
    The non-tumbling mutant \textit{E.~coli} (strain AD63, genetic background AB1157) we studied here is referred to as a "smooth-swimmer" from which the protein CheY whose phosphorylation to CheY-P is responsible for the tumbling process has been genetically removed. The plasmid has been added to this strain so that it is resistant to the antibiotic ampicillin and can express Green Fluorescent Protein (GFP) and be illuminated by blue light. This mutant displays very long residence times on surfaces\cite{junot:tel-03349693} characterized by a noisy circular motion. %

\subsection*{Bacterial suspension}
    To study the transport of \textit{E.~coli} near the edges of the microfluidic channels, a dilute but homogeneous concentration of smooth runner \textit{E.~coli} AD63 suspension (optical density $\approx$ 0.01 to 0.025 at 600 nm ($OD_{600}$) measured with a photometer, average bacteria concentration $n_b \approx 8\times 10^6$ bact./mL) is injected into the channel by a pressure pump. The waste goes to the reservoir through the outlet tubing. In the 3D Lagrangian tracking experiment, the concentration was diluted further by a factor of ten to effectively eliminate collisions. The bacterial suspension is mixed with the Berg Motility Buffer (BMB), a minimum medium that prevents bacterial division and growth but maintains bacterial activity,
    and Percoll (volume fraction $1:1$, matching the density of the liquid).
    
    To prevent bacteria from sticking to PDMS surfaces, microchannels are pretreated by filling them with a $1\%$ BSA solution ($100 \mu L$ mixed with $900 \mu L$ Berg Motility Buffer) with bubbles removed for a duration of not less than 10 minutes before the experiment. Subsequently, the bacteria suspension is filled into the channel by the pressure pump at an applied flow velocity of approximately hundreds of micrometers per second to replace the previous buffer solution. After more than 20 minutes, the bacterial concentration within the channel stabilizes to a level comparable to that of the prepared suspension, and the flow is halted. The experiments are then conducted under quiescent conditions, beginning approximately 2 minutes after the flow is stopped.

\subsection*{Microfluidic device fabrication} 
\label{3channel}

   Microfluidic devices were fabricated using standard soft-lithography techniques. The devices consisted of transparent polydimethylsiloxane (PDMS) microchannels with rectangular cross-sections, a measured constant height of $H = 55 \pm 5~\mu\mathrm{m}$, varying widths ($L$, Fig.~\ref{Setup_MainObserv}(a)), and lengths of several millimeters.

    The fabrication process of the microfluidic device comprised two main stages: master mold generation and PDMS replica molding. First, the device layout was designed using CleWin5 and transferred onto a high-resolution chrome photomask via laser direct writing (mode I, $\mu$PG, Heidelberg Instruments Mikrotechnik GmbH, Heidelberg, Germany), achieving a resolution of 1 $\mu m$. A 4-inch silicon wafer was subsequently spin-coated with a negative photoresist (SU-8 series) to achieve the target channel thickness, followed by UV exposure through a contact mask aligner (Karl Suss MJB4, Munich, Germany) and subsequent thermal crosslinking. Second, the microfluidic channels were replicated by casting a polydimethylsiloxane (PDMS) mixture (RTV-615, 9:1 base-to-curing agent weight ratio) onto the master mold. After degassing and thermal curing at $70^\circ\text{C}$, the PDMS layer was peeled off, and inlets/outlets reservoirs were created using a biopsy punch.

    To provide consistent surface conditions for bacterial swimming, the glass substrate was coated with a $30$-$\mu$m-thick PDMS layer. The final device was assembled by bonding the structured PDMS replica to the PDMS-coated glass substrate via oxygen plasma treatment, followed by a $90^\circ\text{C}$ bake to ensure irreversible bonding.

\subsection*{Images and video acquisition}
    In the experiments, only the fluorescent bacterial bodies were imaged. The main experiment was conducted in a 2D Eulerian system, where bacteria near the bottom surface of the channels were observed using an inverted fluorescent microscope (Zeiss-Observer, Z1) with a x40 objective (ZEISS, N-ACHROPLAN) %
    in the focal plane. In the 2D Eulerian system, videos (image sequences) were taken with a digital high-speed camera (Hamamatsu ORCA-Flash 4.0, C11440 camera) mounted on the microscope for 50 seconds with 500 frames. The focus position is set at a height immediately above the bottom surface where a first homogeneous layer of moving bacteria can be detected. In this way, bacteria are detected between approximately $0$ and $2\mu m$ from the surface (near surface). 
    Through image post-processing, they are detected via their local intensity maximum and size. In the region of interest, the motion both near the channel edges and surfaces can be observed in the 2D Eulerian system. 
    
    Besides, to capture the intrinsic chiral motion radius of bacteria on the infinite flat surface, aiming to measure the distribution of rotational diffusivity $D_r$ and persistence time $\tau_p$, and to investigate the motion of \textit{E.~coli} in 3D approaching the edges, a 3D Lagrangian tracking system developed in the laboratory by Darnige et al\cite{darnige2017lagrangian} with a high magnification objective (C-Apochromat 63 $\times$ 1.2W Korr M27 objective) was used as well. Individual bacteria were tracked using a motorized microscope system designed for automated high-speed tracking of swimming bacteria under various environmental conditions \cite{darnige2017lagrangian}. The system has contributed to significant advancements in understanding bacterial exploration processes, including temporal variability in the run times\cite{figueroa20203d}, Bretherton-Jeffery trajectories in Poiseuille flow\cite{junot2019swimming}, the log-normal distribution of surface residence times\cite{Junot2022}, and the dynamics of frustrated run-and-tumble behavior in nematic liquid crystals\cite{goral2022frustrated}. In our experiments, the microscope stage was computer-controlled to maintain the selected bacterium within the field of view and in focus during tracking. Images (1024 $\times$ 1024 pixels) were acquired at 80 frames per second. Further technical details of the tracking system are provided in Ref.~\cite{darnige2017lagrangian}.

\subsection*{Image analysis for bacteria detection in Eulerian system} 
\label{2DImage_analysis}
   The image analysis is conducted using the ImageJ TrackMate plugin, employing the Laplacian of Gaussian (LoG) detector. Two primary thresholds are utilized: (1) an estimated blob diameter corresponding to the approximate size of bacterial cells and (2) a local intensity maximum. These criteria enable the LoG detector to effectively identify individual bacteria. Following detection, the LAP Tracker is applied, with the maximum distance for frame-to-frame linking set to approximately $\sim 50\mu m$, ensuring accurate tracking of bacteria across sequential images while maintaining consistent identification. In our laboratory, this entire process is automated through MATLAB, which facilitates the integration of Fiji via script-based execution.

\subsection*{Identification of incoming events and edge-swimming direction}

Each continuous segment of a bacterial trajectory within the edge zone is identified. Incoming events are retained only if the distance travelled within the edge zone exceeds a threshold corresponding approximately to 1 s of swimming (see Supplementary Note 2). A single recorded trajectory may contribute several incoming events. The edge-swimming direction is determined from the motion of the bacterium along the edge during the corresponding segment.

\subsection*{Definition of the initial angle} 
\label{initialAng_Definition}

For each incoming event, we define the initial swimming angle $\theta_0$ in the local reference frame of the approached edge. The inward-pointing normal direction of this edge is denoted by $\vec{n}$, and the corresponding positively oriented tangential direction is denoted by $\vec{E}_\mathrm{g}$. 
   The sign convention follows the same bacterium-centered definition as for the incoming angle: $\theta_0=0$ corresponds to motion along the inward normal direction, whereas positive and negative values distinguish the two opposite tangential directions along the edge.
The initial mean velocity vector is computed using the time interval $\Delta t=0.2$ s, %
\begin{equation}
\bar{\mathbf{v}}_0
=
\frac{\mathbf{r}(t_0+\Delta t)-\mathbf{r}(t_0)}{\Delta t},
\end{equation}
where $t_0$ is the time corresponding to the selected initial position.
   The initial angle is then given by
\begin{equation}
\theta_0
=
\mathrm{atan2}
\left(
\bar{\mathbf{v}}_0 \cdot \vec{E}_g,
\bar{\mathbf{v}}_0 \cdot \vec{n}
\right)
\in [-\pi,\pi].
\end{equation}
In contrast to $\theta_{\mathrm{in}}$, which is evaluated only for edge-approaching events and is therefore restricted to $[-\pi/2,\pi/2]$, the initial angle $\theta_0$ can span the full angular range $[-\pi,\pi]$.
One initial condition is defined for each incoming event, following the procedure described in Supplementary Note 2.

\subsection*{Determination of intrinsic \textit{E.~coli}  parameters}

   Smooth runner \textit{E.~coli} near surfaces exhibit circular motion due to hydrodynamic interaction with the wall. To capture their intrinsic kinematic characteristics in an unconfined pool, a drop of bacteria with an extremely dilute concentration (optical density=0.005, i.e., an average bacterial concentration $n_b \approx 4\times10^6$ bact./mL) was confined between two horizontal PDMS-coated glass plates. The height of the spacer that seals these two plates is $h \approx 210 \mu$m, the diameter of this spacer pool is $D \approx 12 mm$. To be noted, the thin PDMS coating layer of $30 \mu$m thickness is used to be consistent with the experimental conditions.

\begin{figure}[tbh]
    \centering
    \includegraphics[width=1.0\linewidth]{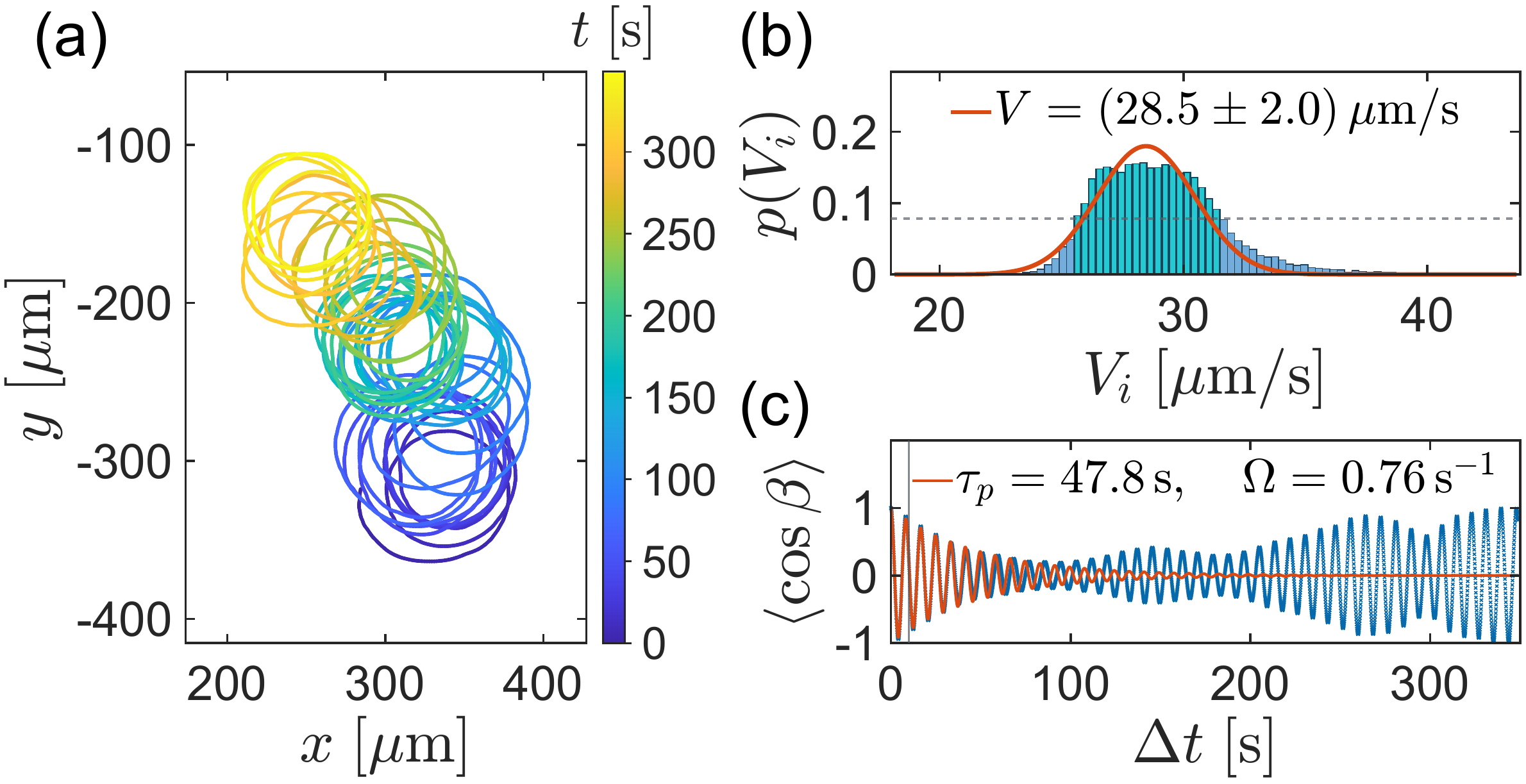}
    \caption{Characterization of bacterial swimming near a surface. (a) Example of the projection onto the $x$--$y$ plane of a 349-second trajectory of a bacterium swimming near the bottom surface of the pool, obtained from 3D Lagrangian tracking. Colour indicates tracking time. (b) Probability density $p(V_i)$ of the instantaneous swimming speed $V_i$ (blue histogram) and its Gaussian fit (orange curve) characterized by parameters $V$ (mode), and $\sigma_{V_i}$ (variance). (c) Orientation autocorrelation function (ACF), $\langle\cos\beta\rangle$, as a function of time lag $\Delta t$, where $\beta$ is the angle between swimming directions separated by $\Delta t$.
    (blue curve) calculated over the entire tracking duration, along with its fitted curve (orange line) based on the first tenth of the tracking time using formula \eqref{eq:ACF function}. The fit yields the persistence time $\tau_p$ and angular frequency $\Omega$.
    }
    \label{fig:Gyration_Traj2D_240310}
    \end{figure}

   To obtain precise radii and other kinematic characteristics for each \textit{E.~coli} trajectory, prolonged tracking is necessary. Therefore, the 3D Lagrangian tracking system enabling the long duration of recording at the surface was employed to capture the movement and distribution of the radius of circular \textit{E.~coli} trajectories near the bottom surface, with a frame rate of $80$ frames per second (fps). Around fifty-three 3D Lagrangian tracks were recorded. An example of one trajectory of more than 300 seconds near the surface is shown in Fig.\ref{fig:Gyration_Traj2D_240310}(a). We observed that \textit{E.~coli} bacteria seem to perform trajectories with a near-constant radius, local with a center that slightly drifts with time; this drift is mainly attributed to Brownian rotational noise. Therefore, an indirect method presented below is used to calculate the average rotational radius of each \textit{E.~coli} bacterium (see also Ref.~\cite{10.1098/rsif.2025.0857}).

   For an individual bacterium, first, its speed distribution (Fig. \ref{fig:Gyration_Traj2D_240310}(b)) can be fitted by a Gaussian curve (yellow line) to get its mode defining the swimming speed $V$. Here, the Gaussian fit is applied exclusively to data points where the probability density function (PDF) exceeds half of its maximum value (indicated by the black dashed line). This method minimizes the influence of fluctuations stemming from the experimental measurements, and the determination of the mode, as a maximum, remains robust.

    Second, the orientation auto-correlation function (ACF) is used to obtain the rotation rate ($\Omega$) of individual bacteria. 
    \begin{equation}
    \begin{aligned}
    \left<\cos\beta(\Delta t)\right>
    &=
    \left<
    \frac{\mathbf{V_i}(t)\cdot\mathbf{V_i}(t+\Delta t)}
    {|\mathbf{V_i}(t)|\,|\mathbf{V_i}(t+\Delta t)|}
    \right> \\
    &=
    \frac{1}{T}
    \sum_{t=0}^{T}
    \left(
    \frac{\mathbf{V_i}(t)\cdot\mathbf{V_i}(t+\Delta t)}
    {|\mathbf{V_i}(t)|\,|\mathbf{V_i}(t+\Delta t)|}
    \right).
    \end{aligned}
    \label{eq:RotationRate}
    \end{equation}

    Here, $\Delta t$ ranges from 0 seconds to the end of the tracking duration. Consequently, a series of average data, $<cos\beta(\Delta t)>$, is obtained and ploted in Fig.\ref{fig:Gyration_Traj2D_240310}(c), which shows a damped oscillation (blue curve). The data is then fitted with an exponentially decaying function (with a characteristic time $\tau_p$) in a sinusoidal envelope (with a pulsation $\Omega$):
    \begin{equation}
     f_{ACF}= e^{-t/ \tau{p}}\cos \Omega t \, ,
    \label{eq:ACF function}
    \end{equation}
    see orange fitting curve of
    Fig.\ref{fig:Gyration_Traj2D_240310}(c). It is important to note that the fitting parameters ($\tau_p$, and $\Omega$) are derived exclusively from the first tenth of the tracking data series due to statistical reasons of self-averaged quantities. Here, $\tau_p$ represents the surface diffusion persistent time, while $\Omega$ corresponds to the rotation rate. 

    Finally, coupling with the above extracted kinematic characteristics, $V$ and $\Omega$, the rotational radius ($R$) of the individual bacteria is determined via 
      $R=V/ \Omega $.
    In addition, the rotational diffusion coefficient can be determined by $D_{R}=1/ \tau_p$. %

\subsection*{Numerical simulation implementation} 
We model the dynamics of $N$ noninteracting bacteria through 2D Brownian dynamics, where position $\mathbf{r}(t)=(x(t),y(t))$ and orientation $\mathbf{e}(t)=(\cos\varphi(t),\sin\varphi(t))$ of each bacterium are updated according to  \cite{Volpe2014}
\begin{equation}\begin{split}
x(t+\Delta t) &= x(t)) + v_0\,\cos\varphi(t)\,\Delta t   + \sqrt{2D_T\,\Delta t}\,w_{x} \\
y(t+\Delta t) &= y(t) + v_0\,\sin\varphi(t)\,\Delta t   + \sqrt{2D_T\,\Delta t}\,w_{y} \\
\varphi(t+\Delta t) &= \varphi(t) - \Omega_0\,\Delta t + \sqrt{2D_r\,\Delta t}\,w_{\varphi}
\end{split}\end{equation}
   where $\Omega_0 > 0$ to model clockwise swimming, and $w_{x}$, $w_{y}$ and $w_{\varphi}$ are Gaussian random numbers with zero mean and standard deviation of unity.
   We chose the time step $\Delta t = 0.01s$.
   Walls are located at positions $y=0$ and $y=L$, the typical size of bacteria is given by $a=1\mu $m and $D_T=k_BT/(6\pi \eta a)$ using room temperature (T=300K) and viscosity of water ($\eta=10^{-3}Pa\,s$).
   If a bacterium hits a wall, we set it back to position $y=a$ (for lower wall) or $y=L-a$ (for upper wall).
   We do not constrain the motion in $x$ direction.
   Furthermore, for $y<\epsilon$ and $y>L-\epsilon$, which define the near-edge region, we set $\Omega_0=0$.
   In agreement with the experimental near wall distance criterium, we use $\epsilon=5\mu$m.
   We determine the incoming angles in the same way as in the experiments, measured at the distance $\epsilon$ from the edges.
   Similarly, to determine whether a bacterium moved left or right after hitting an edge, we measure its displacement $\Delta x$ during the subsequent second, as in the experiments.
   For each simulation we use $N=10^5$ bacterial trajectories starting outside the near-wall region.

\subsection*{Analytical Calculation}
\label{Analytical_theory}

\begin{figure}[tbh] %
   \centering
   \includegraphics[width=0.4\textwidth]{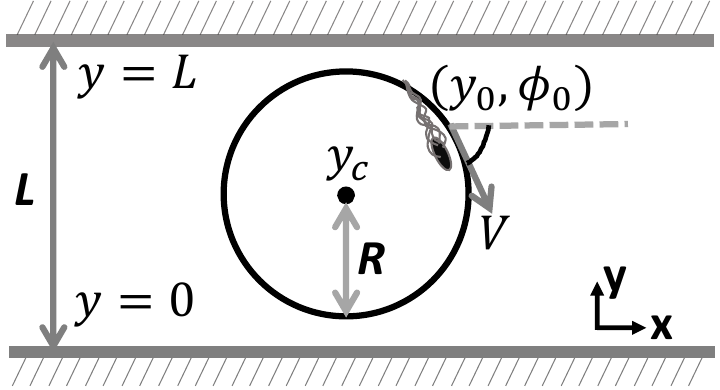}
   \caption{Theoretical parameters. A noise-free, spatially uniform initial condition, defined by the initial angle $\phi$ and position $y$, is assumed for a model bacterium. The bacterium initially undergoes clockwise motion along a circular trajectory with centroid $y_c$ and radius $R$, confined between two boundaries located at $y = 0$ and $y = L$. %
   }
   \label{fig:TheoryParam}
   \end{figure}

To calculate if a circle of radius $R$ hits an edge pointing towards the left or to the right, depends  on the position of the circle center $y_c=y_0-R\cos\phi_0$, where $y_0$ is the initial position and $\phi_0$ the initial orientation, see Fig.~\ref{fig:TheoryParam}.
We assume a uniform distribution in initial position and orientation, $p(y_0,\phi_0)=\frac{1}{2\pi L}$, rotational diffusion is neglected, and chiral particles move following clockwise circular motion.

\bmhead{Case 1: $2R/L<1$: weakly confined particles}  %
   In this case, each trajectory can intersect at most one of the walls, while some trajectories may not intersect the walls at all. Whether a particle moves to the right or left after colliding with a wall depends on whether $y_{c}$ lies inside or outside the channel, respectively.
   The probability of a particle hitting a wall is given by: 
    \begin{equation}
     P_h= \frac{2R}{L}
    \label{eq:initial_state_case1}
    \end{equation}
  The probability that a particle hits (denoted as "h" in the equation) a wall and subsequently moves to the right is:

\begin{equation}
\begin{split}
P(R)_h
&= \frac{1}{\pi L}
\Bigg(
\int_{-\pi/2}^{\pi/2} R\,\mathrm{d}\phi \\
&\qquad\quad
+ \int_{\pi/2}^{3\pi/2}
R(1+\cos\phi)\,\mathrm{d}\phi
\Bigg) \\
&= \frac{2R}{L}
\left(1-\frac{1}{\pi}\right).
\end{split}
\label{eq:initial_state_case1_1}
\end{equation}
where we computed $P(R)_h=2P(R)_h^{\mathrm{lower}}$. Finally, we obtain
    \begin{equation}
     P_{R}= \frac{P(R)_h}{P_h} = 1-\frac{1}{\pi}
    \label{eq:initial_state_case1_2}
    \end{equation}

\bmhead{Case 2: $1< 2R/L< 2$: moderately confined particles} 
In this case, all particles will collide with either one wall or the other. If $y_{c}<0$, the particle will inevitably hit the lower wall and contribute to $P_L$, similarly, if $y_{c}>L$.
In contrast, when $y_{c}$ lies within the channel, it will contribute to $P_R$.

Computing the probability that $y_c$ is inside the channel is equal to
[$ \int_{\max(0,R \cos \phi])}^{\min(L, L+R\cos \phi])} p(y,\phi) \,d\phi dy]$

\begin{equation}
\begin{aligned}
&\int_{\max(0,R\cos\phi)}^{\min(L,L+R\cos\phi)}
p(y,\phi)\,d\phi\,dy \\
&\quad = \frac{1}{2\pi L}
\Bigg(
\int_{-\pi/2}^{\pi/2} L\,d\phi
-R\cos\phi \\
&\qquad\qquad
+ \int_{\pi/2}^{3\pi/2} L\,d\phi
+ R\cos\phi
\Bigg)
\end{aligned}
\label{eq:initial_state_case2}
\end{equation}

which gives
    \begin{equation}
     P_{R}= 1-\frac{2R}{\pi L}
    \label{eq:initial_state_case3}
    \end{equation}

\bmhead{Case 3: $R>L$ strongly confined particles}
In this case, every particle will collide with the wall, but the situation is more complex. For collisions with the upper wall, circular trajectories haves to fulfill
$0<y_c<L$ and they will contribute to $P_{R}$. However, particles can also collide with the upper wall when $y_c >L$, in which case they will contribute to $P_{L}$ (see Fig.~\ref{fig:Sketch_Mechanism}(c)). Third, now particles with $y_c <0$, meaning their center lies below the opposite wall, can also collide with the upper wall. These particles will contribute to $P_{R}$, but special care must be taken when performing the integration. Only certain orientations will lead to collisions with the upper wall, as the circular trajectory intersects both walls of the channel, and varying the initial $\phi_0$ could result in a collision with either the upper or the lower wall. After carefully defining the integration bounds, we obtain: 

    \begin{equation}
    \begin{split}
    P_R = \frac{1}{\pi L}
    \Bigg[
    &L\arccos\left(-\frac{L}{R}\right)
    -L\arccos\left(\frac{R-L}{R}\right) \\
    &+ R\sqrt{\frac{R^2-L^2}{R^2}}
    -R\sqrt{\frac{L(2R-L)}{R^2}} \\
    &+ R\arccos\left(\frac{R-L}{R}\right)
    -R
    \Bigg].
    \end{split}
    \end{equation}

\section*{Data Availability} 
The data that support the plots within this paper and other findings of this study are available from the corresponding author upon request. 

\section*{Code Availability} 
The simulation code and output data are available upon reasonable request
to the corresponding author.

\bibliography{references-merged}

\section*{Acknowledgements}
A.L., E.C. and P.Z. gratefully acknowledge support European Union’s Horizon 2020 research
and innovation program ``PHYMOT'' under the Marie Skłodowska-Curie Grant Agreement No. 955910. A.L. and E.C. acknowledge the support of the  Institut Universitaire de France (IUF). We also gratefully acknowledge the ongoing technical contribution of the IPGG Technological Platform (joint service unit CNRS UAR~3750). This research was funded in whole or in part by the Austrian Science Fund (FWF) 10.55776/PIN1467025.

\section*{Author contributions} 
A.Z. and A.L. designed the study, and P.Z., A.Z., and A.L. wrote the paper. 
P.Z. performed experiments and did the data analysis. 
S.K. developed the code and performed simulations. F.C. and A.Z. performed theoretical calculations.
P.Z. and S.K. analyzed results. 
E.C., A.Z. and A.L. discussed results and reviewed and commented on the manuscript.

\section*{Competing interests}
The authors declare no competing interests.

\section*{Additional information}
\noindent\textbf{Supplementary information} The online version contains supplementary material.

\section*{Data availability}

Data will be available on request.

\end{document}